\documentclass[10pt,a4paper,twocolumn]{article}
\usepackage[margin=2cm,columnsep=0.6cm]{geometry}
\usepackage[T1]{fontenc}
\usepackage[utf8]{inputenc}
\usepackage{mathptmx}
\usepackage{xcolor}
\usepackage{graphicx}
\usepackage{subcaption}
\usepackage{amssymb}
\usepackage{amsmath}
\usepackage{chemformula}
\usepackage{amsthm}
\usepackage{wasysym}
\usepackage[sort&compress]{natbib}
\setcitestyle{numbers,square,comma}
\usepackage{authblk}
\usepackage[hidelinks]{hyperref}
\usepackage{lineno}

\title{Influence of Deposition Parameters on the Properties of $\rm Gd_2O_3$ Thin Films Deposited by Ion-Assisted Electron-Beam Evaporation}

\author[1,*]{Roman Pribyl}
\author[1]{Jindrich Oulehla}
\author[1]{Andy Riha}
\author[1]{Miroslava Hola}
\author[1]{Bretislav Mikel}
\affil[1]{Institute of Scientific Instruments of the Czech Academy of Sciences, Královopolská 147, 61200 Brno, Czech Republic}
\affil[*]{Corresponding author: pribyl@isibrno.cz}
\date{}

\begin{document}

\twocolumn[
\begin{@twocolumnfalse}
\maketitle
\begin{abstract}
Gadolinium oxide ($\rm Gd_2O_3$) is a promising high-index material for ultraviolet optics thanks to its wide optical band gap and relatively high refractive index. In this study, $\rm Gd_2O_3$ thin films were deposited by electron-beam evaporation with and without plasma ion assistance, and the effects of oxygen flow rate ($5$--$20\:\mathrm{sccm}$), deposition rate ($0.25$--$1.5\:\mathrm{nm/s}$), and bias voltage of the APS Pro plasma source ($0$--$120\:\mathrm{V}$) were systematically investigated. Chemical composition, optical constants, crystallinity, surface morphology, and film stress were characterized by X-ray photoelectron and infrared spectroscopy, spectroscopic ellipsometry, spectrophotometry, atomic force microscopy, X-ray diffraction, and laser interferometry. Within the investigated range, the film properties are controlled mainly by the ion energy, while the oxygen flow has little effect on the chemical composition. Using a bias voltage of $100\:\mathrm{V}$ and above densifies the films, raises their refractive index, and removes the gadolinium hydroxycarbonate that otherwise forms throughout the volume of the porous films during air exposure. The film stress changes from compressive in the porous films to low tensile at 100~V and 10--15~sccm O$_2$, and becomes compressive again at higher ion energy and discharge power, so it can be matched to compressive SiO$_2$ in multilayers. The densification also shifts the absorption edge to lower energies and raises the optical losses at 257~nm from below 1\,\% in the non-assisted films to 3.7--8.0\,\% in the dense films of about 120~nm. The results map the process window in which Gd$_2$O$_3$ forms dense, carbonate-free, and mechanically stable films for use in the ultraviolet.
\end{abstract}
\vspace{0.5em}
\vspace{1.5em}
\end{@twocolumnfalse}
]

\section{Introduction}\label{introduction}

The performance of any optical component depends on a long list of variables, from surface flatness and roughness to material isotropy and homogeneity. One of the most effective ways to improve optical component properties is the deposition of optical thin films, which allow the reflectance, transmittance, and overall spectral response of a surface to be tailored to the selected substrate itself. A small group of coating materials, especially $\rm SiO_2$, $\rm TiO_2$, $\rm Ta_2O_5$, $\rm Nb_2O_5$, and $\rm Al_2O_3$, has been studied exhaustively over several decades, and their deposition behavior, optical constants, and long-term stability are documented in extensive detail~\cite{Ritter1976, Macleod1986, Martin1986, Kaiser2003, Stenzel2014, Macleod2018, Granata2020}.

However, these materials are optimized mainly for the visible (VIS) and near-infrared (NIR) regions. Meanwhile, the demand in the ultraviolet (UV) is growing steadily, driven by excimer lasers such as KrF (248~nm) and XeCl (308~nm)~\cite{Basting2005}, deep-UV lithography~\cite{Jain1982}, UV-C disinfection and water treatment based on AlGaN light-emitting diodes~\cite{Kneissl2019}, laser-induced fluorescence (LIF), and laser-induced breakdown spectroscopy (LIBS) diagnostics~\cite{KohseHoinghaus1994, Hahn2010, Hahn2012}. All of these applications require coatings whose absorption, scattering, and spectral stability hold up under high photon energies, and in most of them the properties of the coating limit the achievable performance.

The UV is also where the available material set starts to run thin. A useful UV coating material must combine wide band gap, low defect density, a high packing density to resist atmospheric moisture, mechanical stability under high photon flux, and a refractive index that contrasts usefully with a low-index partner, most often $\rm SiO_2$. Several materials satisfy these requirements in the VIS–NIR spectral range but become less suitable towards the UV. For example $\rm TiO_2$, $\rm Ta_2O_5$, and $\rm Nb_2O_5$ have high refractive index but band gaps only roughly $3.2$ to $4.0\:\rm eV$~\cite{Ritter1976, Mero2005, Stenzel2014}. Therefore, all aforementioned oxides become strongly absorbing below approximately $300\:\rm nm$. The materials that remain transparent, chiefly $\rm SiO_2$ and $\rm Al_2O_3$, sit at the low and middle end of the refractive index scale, at about $1.48$ and $1.65$ in the near-UV~\cite{Kaiser2003, Stenzel2015}. A stack built from these two materials alone offers relatively low refractive index contrast of about $0.2$, so achieving useful reflectance requires a large number of layer pairs, with the accompanying penalties in total optical thickness, accumulated stress, deposition time, and cumulative defect density. The low index contrast also confines the stack to a narrow reflection band, regardless of the number of layers~\cite{Macleod2018, Yoshida2025}.

The established high-index material for this region is $\rm HfO_2$~\cite{Mero2005, Fu14a, Kozlov2019}, which partially closes the gap but not without cost. Its UV absorption in evaporated films depends strongly on stoichiometry and densification, so the usable transparency limit typically lies well above the bulk absorption edge~\cite{Stenzel2011HfO2, Yuan2026}. $\rm HfO_2$ can crystallize readily during growth and annealing, producing grain boundaries that scatter, promote moisture uptake, and can leave the refractive index inhomogeneous through the film thickness. Its very high melting point makes electron-beam evaporation demanding, and ion-assisted films tend toward high compressive stress~\cite{Stenzel2011HfO2, Stenzel2011mixed}. Hafnium is also a comparatively costly raw material, as it must be separated from zirconium, which becomes a practical concern for daily usage in thick stacks and large area optics. The list of high-index materials usable deep into the UV therefore remains short, limited to a few wide-gap oxides alongside the fluorides used at shorter wavelengths~\cite{Zukic90a, Ristau02a, Kaiser2003}, each compromised in some respect.

Among the rare-earth sesquioxides, gadolinium oxide ($\rm Gd_2O_3$) occupies a particularly favorable position. It combines a wide optical band gap of approximately $5.3$ to $5.8\:\rm eV$ with a relatively high refractive index of $n \approx 2.0$ in the near-UV~\cite{Sahoo2003, Senthilkumar2005, Mishra2015}, placing it among the higher-index materials that remain transparent into the UV. It is chemically and thermally stable, adopts the cubic bixbyite structure at room temperature in bulk~\cite{Mishra2015}, although a denser monoclinic phase can form in films deposited under energetic conditions~\cite{Grave2014}. A further advantage follows from its electronic structure: the $\rm Gd^{3+}$ ion has a half-filled $4f^7$ shell with an $^8S_{7/2}$ ground state, and its first excited $4f$ level ($^6P_{7/2}$) lies about $4\:\rm eV$ higher, corresponding to roughly $311\:\rm nm$~\cite{Dieke1968}. The VIS and near-UV are therefore free of the dense intra-$4f$ absorption manifolds that compromise most other lanthanide oxides as optical coating materials, and the $4f$-$4f$ transitions that do occur at shorter wavelengths are spin-forbidden and very weak. $\rm Gd_2O_3$ thus retains the high polarizability and density characteristic of the rare-earth oxides without the strong discrete absorption features that usually accompany them.

Despite this, $\rm Gd_2O_3$ remains comparatively little studied as an optical coating material. Most of the existing literature concerns high-$k$ gate dielectrics~\cite{Kwo2000, Kwo2001} and luminescent host materials~\cite{Wellenius2010}. But, due to the different applications, the deposition methods and the relevant figures of merit differ substantially from those of optical coatings. Optical films have been prepared by pulsed laser deposition~\cite{Mishra2015}, and reactive electron-beam evaporation without ion assistance as a function of oxygen pressure and evaporation rate~\cite{Sahoo2003, Senthilkumar2005}. However, our study builds on this knowledge by examining the effect of ion assistance, which is well recognized in optical coatings for improving the stability and performance of optical thin films \cite{Martin1986, Kaiser2003}. We linked the ion assistance, as well as other principal deposition parameters, to the chemical composition, optical constants, microstructure, surface morphology, and film stress within a single material system.

That link between deposition parameters and studied properties is not trivial for rare-earth oxides deposited by electron-beam evaporation. The oxide dissociates partially during the evaporation, so films grow oxygen-deficient unless oxygen is supplied during deposition~\cite{Pulker1999, Sahoo2003}. If the deposited films are oxygen-deficient, they form suboxide states that introduce absorption in exactly the spectral region the coating is intended to serve. Secondly, evaporation without ion assistance produces porous, columnar films that adsorb atmospheric water~\cite{Macleod1986}, shifting the refractive index, degrading spectral stability, and in rare-earth oxides, promoting hydroxide and carbonate formation at the surface~\cite{Barreca2007, Ramana2011}. Plasma ion-assisted deposition (PIAD) addresses the packing density problem but introduces coupled variables of its own. Energetic ion bombardment densifies the growing film while simultaneously driving preferential sputtering and building compressive stress that can reach levels at which adhesion becomes limiting~\cite{Martin1986, Kaiser2003, Stenzel2011HfO2}. Oxygen supply, deposition rate, and ion energy are therefore not independent process knobs but coupled ones.

This study maps these deposition parameters systematically. The influence of the deposition rate and the oxygen flow rate on the properties of $\rm Gd_2O_3$ films deposited by electron-beam evaporation was first established without ion assistance. Then, the APS Pro plasma source (B\"uhler) was introduced to improve film density and uniformity, and the effect of the oxygen flow rate was re-examined as a function of the bias voltage, which controls the energy of the assisting ions. By correlating the chemical composition, structure, stress, and optical properties of the films, we identify the deposition conditions under which $\rm Gd_2O_3$ forms dense, low-absorbing, and mechanically stable films suitable for UV optical applications.

\section{Experimental}\label{experimental}

The $\rm Gd_2O_3$ films were deposited by electron-beam evaporation with and without plasma ion assistance and characterized by X-ray photoelectron spectroscopy (XPS) and Fourier-transform infrared spectroscopy (FTIR) for chemical composition, by UV-VIS spectrophotometry and spectroscopic ellipsometry for the optical constants and band gap, by atomic force microscopy (AFM) for surface topography, by X-ray diffraction (XRD) for crystallinity, and by scanning laser interferometry for film stress.

\subsection{Deposition process}
Thin $\rm Gd_2O_3$ films were deposited by electron-beam evaporation onto four types of substrate: double-side-polished Czochralski-grown silicon (Si) wafers, $525\:\rm\mu m$ thick ($15\times15\:\rm mm$), for optical characterization and FTIR; double-side-polished Si wafers, $325\:\rm\mu m$ thick ($30\times10\:\rm mm$), for film stress measurements; 1-inch polished JGS1 UV-grade fused silica windows, $500\:\rm\mu m$ thick ($\diameter\,25\:\rm mm$), for transmittance measurements; and one-side-polished Si wafers, $525\:\rm\mu m$ thick ($15\times10\:\rm mm$), for the remaining techniques. All substrate types were coated simultaneously in each deposition run, and the sample holder rotated during plasma pretreatment and deposition at a speed of approx. 30~revolutions per minute.

$\rm Gd_2O_3$ granulate (Heeger Materials, grain size $1\text{--}3\:\rm mm$, purity $99.9\:\%$) was placed into a molybdenum liner inserted in an indirectly water-cooled Cu crucible as the evaporation source. Depositions were carried out in a SYRUSpro 710 system (Bühler) equipped with an APS~pro plasma ion source. The chamber was evacuated to a base pressure of $8\times10^{-6}\:\rm mbar$ and the substrates were preheated to $\approx280\:^\circ\rm C$. Prior to deposition, the substrates were treated with the APS~pro source to improve film adhesion ($U_\mathrm{B}=120\:\rm V$, $Q_\mathrm{Ar}= 10\:\rm sccm$, $Q_\mathrm{O_2}= 5\:\rm sccm$, $t=8\:\rm min$). Film growth was monitored with a quartz crystal microbalance (QCM) with set parameters of $\rho=7.407\:\rm g/cm^3$ and Z-ratio $=0.4$, and the target thickness of $150\:\rm nm$. The deposition conditions for the full parametric series are summarized in Table~\ref{tab:dep_cond}.

The final thicknesses obtained from ellipsometry deviate from the $150\:\rm nm$ target for two independent reasons. First, the QCM responds to deposited mass, so films differing in packing density and stoichiometry, and therefore in mass density, reach different physical thicknesses at the same indicated value. Second, the tooling factor was adjusted between deposition groups (110 for S1--S3, 116 for S4--S6, and 113 for the remaining runs), which changes the deposited mass by up to about $3\:\%$ between the groups. The ellipsometric thicknesses in Table~\ref{tab:dep_cond} are the actual thicknesses of the films and are used for all normalizations (Sec. \ref{sec:ftir}).

The investigated parameter ranges correspond to those commonly employed in the deposition of other oxide coating materials, so that the observed trends can be related directly to established practice in the field. The influence of the oxygen flow rate $Q_\mathrm{O_2}$ between 5 and $15\:\rm sccm$ was examined first, in order to establish the flow required to obtain oxygen-rich films with a stoichiometry closest to $\rm Gd_2O_3$. The deposition rate $R$ was varied next, from $0.25\:\rm nm/s$ to $1.5\:\rm nm/s$. Although the highest rate yielded the highest refractive index (see Section~\ref{sec:optics}), the difference between $1.0\:\rm nm/s$ and $1.5\:\rm nm/s$ is small. Moreover, such a high rate could compromise thickness control in UV filter stacks, where individual high-index layers are only a few tens of nanometers thick. Therefore, the subsequent optimization of the ion source was performed at $R=1\:\rm nm/s$.

Within the first group of ion-assisted depositions (S7--S9), an additional film was attempted at a bias voltage of $U_\mathrm{B}=150\:\rm V$, but the ion source did not operate stably at this setting and the corresponding data are omitted. Stable operation at higher bias would require an increased argon flow into APS Pro ion source (argon in APS Pro acts as protection against $\rm LaB_6$ cathode oxidation). This was not pursued, since the resulting rise in background pressure would increase the probability of gas-phase collisions and could introduce additional absorption in the deposited films. Secondly $U_\mathrm{B}=100\:\rm V$ showed better results than $U_\mathrm{B}=120\:\rm V$, which indicates that the chosen interval was broad enough to find the optimal conditions for high-quality $\rm Gd_2O_3$ optical coating.

\begin{table*}[htbp]
  \centering
  \caption{Deposition conditions and film properties of samples S1--S15: $R$ is the deposition rate, $Q_\mathrm{O_2}$ and $Q_\mathrm{Ar}$ the oxygen and argon flows, $p$ the deposition pressure, $U_\mathrm{B}$ the bias voltage, $U_\mathrm{D}$ the discharge voltage, $d$ and $d_\mathrm{EMA}$ the thicknesses of the film and of the EMA surface layer from the ellipsometric fit, and $\sigma$ and $\tau$ the RMS roughness and autocorrelation length from one-dimensional AFM analysis.}
    \label{tab:dep_cond}
  \begin{tabular}{lccccccccccc}
    \hline
    Sample & $R$ & $Q_\mathrm{O_2}$ & $p$ & $Q_\mathrm{Ar}$ & $U_\mathrm{B}$ & $U_\mathrm{D}$ & Tooling & $d$ & $d_\mathrm{EMA}$ & $\sigma$ & $\tau$ \\
           & [nm/s] & [sccm] & [$10^{-4}$\:mbar] & [sccm] & [V] & [V] & [\%] & [nm] & [nm] & [nm] & [nm] \\
    \hline
    S1  & 0.25 & 5  & 0.8 & 0  & 0   & --  & 110 & 165.2 & 4.6 & 1.10 & 26.8 \\
    S2  & 0.25 & 10 & 1.0 & 0  & 0   & --  & 110 & 169.5 & 5.3 & 1.36 & 30.9 \\
    S3  & 0.25 & 15 & 1.7 & 0  & 0   & --  & 110 & 173.2 & 4.7 & 2.20 & 23.3 \\
    S4  & 0.5  & 15 & 1.6 & 0  & 0   & --  & 116 & 150.1 & 5.5 & 1.72 & 19.7 \\
    S5  & 1    & 15 & 1.7 & 0  & 0   & --  & 116 & 138.2 & 6.9 & 1.72 & 18.6 \\
    S6  & 1.5  & 15 & 1.7 & 0  & 0   & --  & 116 & 134.2 & 7.6 & 1.46 & 20.3 \\
    S7  & 1    & 15 & 3.4 & 10 & 100 & 114 & 113 & 121.0 & 1.8 & 1.15 & 21.9 \\
    S8  & 1    & 15 & 3.6 & 10 & 60  & 55  & 113 & 147.8 & 9.8 & 1.74 & 21.3 \\
    S9  & 1    & 15 & 3.4 & 10 & 120 & 125 & 113 & 119.0 & 2.4 & 0.64 & 17.0 \\
    S10 & 1    & 10 & 3.0 & 10 & 100 & 100 & 113 & 117.9 & 2.7 & 1.03 & 15.9 \\
    S11 & 1    & 10 & 3.1 & 10 & 60  & 56  & 113 & 154.9 & 7.0 & 1.81 & 17.7 \\
    S12 & 1    & 10 & 3.1 & 10 & 120 & 115 & 113 & 118.6 & 2.9 & 1.52 & 19.4 \\
    S13 & 1    & 20 & 4.0 & 10 & 100 & 120 & 113 & 120.9 & 1.5 & 0.81 & 12.9 \\
    S14 & 1    & 20 & 4.1 & 10 & 60  & 66  & 113 & 136.3 & 9.2 & 1.86 & 22.5 \\
    S15 & 1    & 20 & 4.0 & 10 & 120 & 130 & 113 & 119.5 & 1.1 & 0.65 & 19.1 \\
    \hline
  \end{tabular}
\end{table*}

\subsection{Chemical characterization}
The surface chemical composition of the films was examined by XPS using an Axis Supra spectrometer (Kratos Analytical) with a monochromatic Al\,K$\alpha$ source ($h\nu = 1486.69$~eV). The base pressure during the measurement was approximately $3.5\times10^{-8}$~mbar (slightly higher pressure is caused by the use of an ion gun). Photoelectrons were collected at an emission angle of $0^\circ$ with respect to the surface normal from an analysis area of $\approx700\times300\:\rm\mu m^2$. Survey spectra were acquired at a pass energy of 80~eV with a step of 1~eV, and high-resolution spectra of the C\,1s, O\,1s, Gd\,4d, Gd\,3d, and Ar\,2p regions at a pass energy of 20~eV with a step of 0.1~eV. Charge compensation was applied throughout using the coaxial low-energy electron neutralizer, and binding energies were referenced to the C--C component of C\,1s at 284.8~eV. Spectra were recorded before and after 6~min of etching with argon clusters of approximately 1000 atoms (Ar$_{1000}^{+}$) at 10~keV, corresponding to about 10~eV per atom, rastered over a $3\times3$~mm area. Because the library sensitivity factors can carry systematic errors, the quantification was referenced to the $\rm Gd_2O_3$ evaporation material, measured as a powder under identical conditions at two positions.

The spectra were processed in CasaXPS (Casa Software Ltd.) using the instrument transmission function and Shirley backgrounds. The O\,1s and C\,1s spectra were fitted with GL(10) and GL(30) components, respectively, with the constraints given in the Supplementary file. An additional Gd-related satellite under the C\,1s region was fitted with fixed position and width and excluded from quantification \cite{WandeltBrundle1985}. Gd was quantified from the Gd 4d region area without component fitting, because its multiplet structure, broadened by the short core-hole lifetime \cite{Ogasawara1994}, cannot be described by a small number of components. The lattice oxygen fraction is defined as the area of the lattice component divided by the total O\,1s area.

Infrared transmittance spectra were recorded at normal incidence in the main sample compartment of an evacuated Bruker Vertex~70v spectrometer between 4000 and 400\:cm$^{-1}$, with a resolution of 4\:cm$^{-1}$ and 512~scans. For each film, the relative absorbance was calculated from the transmittance of the coated wafer, $T_{\mathrm{f+Si}}$, and the mean transmittance of two uncoated reference wafers from the same batch, $T_{\mathrm{Si}}$:
\begin{equation}
  A_{\mathrm{rel}}(\tilde\nu) = -\log_{10}\!\left[\frac{T_{\mathrm{f+Si}}(\tilde\nu)}{T_{\mathrm{Si}}(\tilde\nu)}\right].
  \label{eq:arel}
\end{equation}
This suppresses the substrate absorption: the residual amplitude of the Si two-phonon band near 610\:cm$^{-1}$ was below 3\:\% of its value in the bare wafer, and that of the interstitial-oxygen band at $\approx 1107\:\rm cm^{-1}$ below 6\:\%, reflecting small differences in oxygen content between wafers, and neither band overlaps with the evaluated regions. Because $A_\mathrm{rel}$ also contains the reflection and interference contributions of the film, a linear baseline was subtracted separately in each evaluated region, anchored at 2600--2630 and 3870--3900\:cm$^{-1}$ for the O--H stretching band and at 1250--1280 and 1870--1900\:cm$^{-1}$ for the carbonate $\nu_3$ band. The band areas were integrated over 2800--3750 and 1300--1620\:cm$^{-1}$, respectively, and normalized to the film thickness $d$ obtained from ellipsometry (Table~\ref{tab:dep_cond}).

\subsection{Optical characterization}
Variable-angle spectroscopic ellipsometry was measured on a J.A. Woollam RC2 dual-rotating-compensator ellipsometer from 190 to 1700$\:\rm nm$ at incidence angles of 45--80$^\circ$ in 5$^\circ$ steps, and the data were analyzed in CompleteEASE version 6.75. Below the Si band edge, the signal is dominated by incoherent reflection from the uncoated back side of the wafer, so the analysis was first limited to 1.3--6.5$\:\rm eV$. Fitting the full range with an incoherent backside correction changed the band gap by only $\approx0.003\:\rm eV$, and the sub-gap oscillator amplitude by $\approx1.6\:\%$, so the choice of range does not affect the results.

The model was built in several steps. First, a Cauchy dispersion was fitted in the transparent region (400--800$\:\rm nm$) to obtain the film thickness and surface roughness. The layer was then converted to a Kramers--Kronig consistent B-spline and fitted over 1.3--6.5$\:\rm eV$ to obtain the shape of the dielectric function without assuming an oscillator model. This shape was then described by a Cody--Lorentz oscillator~\cite{Ferlauto2002} and a UV pole, which were refitted directly to the measured $\Psi$ and $\Delta$. A surface roughness layer (Bruggeman EMA, $50\:\%$ void~\cite{Bruggeman1935, Aspnes1979}) and a thickness non-uniformity of $3.5\:\%$ were included for all samples. Substrate thickness and backside reflections were fitted sequentially and then fixed.

To ensure comparability across the series and to avoid parameter correlation, the following parameters were fixed at common values for all samples: $\epsilon_\infty = 1$, the UV pole energy at $11\:\rm eV$, the Cody--Lorentz resonance energy $E_0 = 7.2\:\rm eV$, which lies above the measured range, and the transition energy $E_\mathrm{p} = 0.9\:\rm eV$, which separates the absorption onset from the Lorentzian region. Varying $E_\mathrm{p}$ between 0.5 and 1.1$\:\rm eV$ changed the MSE by less than $10\:\%$ for both porous and dense films. The fitted parameters were the film thickness, surface roughness, UV pole amplitude, and the oscillator amplitude, broadening, and gap $E_\mathrm{g}$. The Urbach tail was not included ($E_\mathrm{t} = 0$), because its parameters were not determined by the data (MSE change below $3\:\%$).\footnote{For films of this thickness ellipsometry is insensitive to $k$ below $\approx\:10^{-2}$~\cite{Hilfiker2008, Fujiwara2007}.} Sub-gap absorption was therefore determined from spectrophotometry (Section~\ref{sec:subgap}). Including a tail constrained by the spectrophotometric absorption changed $E_\mathrm{g}$ by less than $0.05\:\rm eV$. Besides $E_\mathrm{g}$, the absorption edge is characterized by $E_{04}$ \cite{Fujiwara2007}, the photon energy at which the absorption coefficient $\alpha = 4\pi k/\lambda$ reaches $10^4\:\rm cm^{-1}$, which is less dependent on the oscillator model. The systematic uncertainty of $E_\mathrm{g}$ associated with the choice of fixed parameters is estimated at $\pm0.05\:\rm eV$.

Transmittance and reflectance were measured on the JGS1 substrates using Agilent Cary 7000 UV-VIS-NIR spectrophotometer with the Universal Measuring Accessory (UMA). The transmittance spectra were collected at a $0^\circ$ incidence, the reflectance spectra were collected at a $6^\circ$ incidence, which is the minimum value possible with the UMA without blocking the incident beam. The measured spectral range was 190 nm to 2800 nm with a spectral resolution of 1 nm. A baseline (100~\% T) and a zero baseline (0~\% T) was collected before the measurements to compensate for any background noise.

Spectrophotometry was used to track the aging of the films on a short timescale, as the spectrophotometer is located next to the deposition system and allows measurements within minutes of venting, whereas spectroscopic ellipsometry was performed at a separate facility. Because the spectral positions of the interference extrema depend directly on the product of refractive index and physical thickness, small changes in either are detectable as fringe shifts without any modeling. Spectra were recorded immediately after venting the chamber and again after $\approx48\:\rm h$ of exposure to ambient air,\footnote{Measurements after $\rm\approx10~days$ of aging showed no further change within the measurement uncertainty.} and the shift of the interference maxima was used as a measure of the change in optical thickness. This was applied to both the ion-assisted and non-assisted films to compare their stability. The spectra were additionally used as an independent check on the optical constants obtained from ellipsometry by comparing the measured transmittance with that calculated from the ellipsometric $n$ and $k$. The optical losses were calculated as $L = 1 - R - T$ from the transmittance at normal incidence and the reflectance at 6$^\circ$, and the losses of an uncoated JGS1 substrate, measured in the same session, were subtracted.

\subsection{Structural and morphological characterization}
AFM was used to analyze the surface topography and roughness of the deposited films. Measurements were performed in tapping mode using a Dimension Icon (Bruker) with ACT probes (radius of curvature $\approx6\:\rm nm$, AppNano). Due to the low surface roughness of the films, the sharpness of the AFM tip was monitored between the measurements using an RS12M standard (Bruker) to ensure sufficient resolution. For accurate evaluation of the RMS roughness ($\sigma$) and the autocorrelation length ($\tau$), scans were performed over a $500\times500\:\rm nm$ area with a scanning rate of $\approx0.25\:\rm Hz$. Both quantities were obtained from one-dimensional analysis of the height profiles in the freeware Gwyddion~\cite{Necas11a}.

The crystal structure was examined by X-ray diffraction on a Rigaku SmartLab diffractometer (3\:kW) with Cu\,K$\alpha$ radiation (40\:kV, 30\:mA) in parallel-beam geometry, using $5^\circ$ Soller slits on the incident and receiving sides, a 1.0\:mm incident slit, a 10\:mm length-limiting slit, a $0.5^\circ$ parallel slit analyzer, and a D/teX Ultra detector in 0D mode. $2\theta$ scans over $20$--$65^\circ$ were recorded at a fixed incidence angle of $\omega = 7^\circ$ ($1^\circ$/min, step $0.01^\circ$). This geometry suppresses the reflections of the single-crystal Si substrate, probes crystallites whose diffracting planes are tilted by 3--$25.5^\circ$ from the film surface, and at this incidence angle, the X-ray penetration depth exceeds the film thickness~\cite{Birkholz2006}. The uncoated substrate was measured in the same geometry with the same counting time per point to identify substrate-related features. Peak positions, heights above the background, and widths at half maximum were read directly from the patterns after removing single-point spikes with a five-point median filter.

\subsection{Film stress}
The residual film stress was determined from the change in substrate curvature caused by the film. For each film, two $30\times10\:\rm mm$ stripes, cut parallel and perpendicular to the primary flat of the (100) wafer, i.e.\ along the two equivalent $\langle110\rangle$ directions, were measured before and after deposition with a Fizeau laser interferometer (Zygo Verifire XPZ). The height maps were evaluated with a custom Python program. Each map was first rotated so that the stripe edges were parallel to the axes, using robust line fits to the four sample edges, and the before and after maps were matched by their fine surface texture, which also confirmed that the same face had been measured. After excluding a 0.5\:mm wide zone along the edge of the measured area, a cylindrical surface $z = Ax^2 + Dx + Ey + F$ was fitted with $x$ along the stripe, giving the curvature $\kappa = 2A$ along its length. An additional full paraboloid fit served as a check that the stripes bent cylindrically along their length without a significant twist component. The stress was obtained from the change of curvature, $\Delta\kappa = \kappa_\mathrm{after}-\kappa_\mathrm{before}$, with the Stoney equation~\cite{Stoney1909}:
\begin{equation}
  \sigma_\mathrm{f} = \frac{E_\mathrm{s}}{1-\nu_\mathrm{s}}\,\frac{h_\mathrm{s}^2}{6\,d}\,\Delta\kappa,
  \label{eq:stoney}
\end{equation}
where $h_\mathrm{s}$ is the substrate thickness and $d$ the film thickness. Because only the change of curvature enters, the initial bow of the substrate cancels. The Searle parameter $\beta = w^2/(R\,h_\mathrm{s})$, where $w$ is the stripe width and $R$ the radius of curvature, was below 0.02 for all stripes, indicating plate-like rather than beam-like bending~\cite{Searle1920}. Therefore, the biaxial modulus $E_\mathrm{s}/(1-\nu_\mathrm{s}) = 180.5\:\rm GPa$ was applied~\cite{Brantley1973, Janssen2009}. Because $h_\mathrm{s}$ enters Eq.~\eqref{eq:stoney} squared, the nominal thickness tolerance of $\pm25\:\rm\mu m$ alone would cause an uncertainty of about $\pm15\:\%$. To decrease this systematic error, the substrate thickness was additionally measured by a needle micrometer. The two stripes of each film agreed within 2.6\:\%, and the reported values are their mean, with half of their difference as the uncertainty. Positive values denote tensile stress and negative values compressive stress. Because the measurement was performed at room temperature, the reported values are total residual stresses, including the thermal contribution from cooling from the deposition temperature of $280\:^\circ\rm C$.

\section{Results and discussion}\label{resultsANDdiscussion}
The films form three overlapping series (Table~\ref{tab:dep_cond}). Samples S1--S3 vary the oxygen flow at the lowest deposition rate without ion assistance, S3--S6 vary the deposition rate at a constant oxygen flow of $15\:\rm sccm$, and S7--S15 form a $3\times3$ grid of oxygen flow ($10$, $15$, and $20\:\rm sccm$) and bias voltage ($60$, $100$, and $120\:\rm V$) with ion assistance at $R=1\:\rm nm/s$. Sample S5, deposited at the same rate and oxygen flow as S7 but without ion assistance, links the two groups and serves as the reference for the effect of the plasma source. The results are presented from chemical composition toward optical properties. XPS and FTIR first establish the stoichiometry and the incorporation of hydroxyl and carbonate species. XRD, AFM, and stress measurements then describe crystallinity, surface morphology, and densification. Finally, we interpret the optical constants obtained from ellipsometry and spectrophotometry in terms of these properties.

\subsection{Surface chemical composition and bonding (XPS)}\label{sec:xps}

\begin{figure*}[htbp]
  \centering
  \begin{minipage}[c]{0.5\textwidth}
    \centering (a)\\[2pt]
    \includegraphics[width=\linewidth]{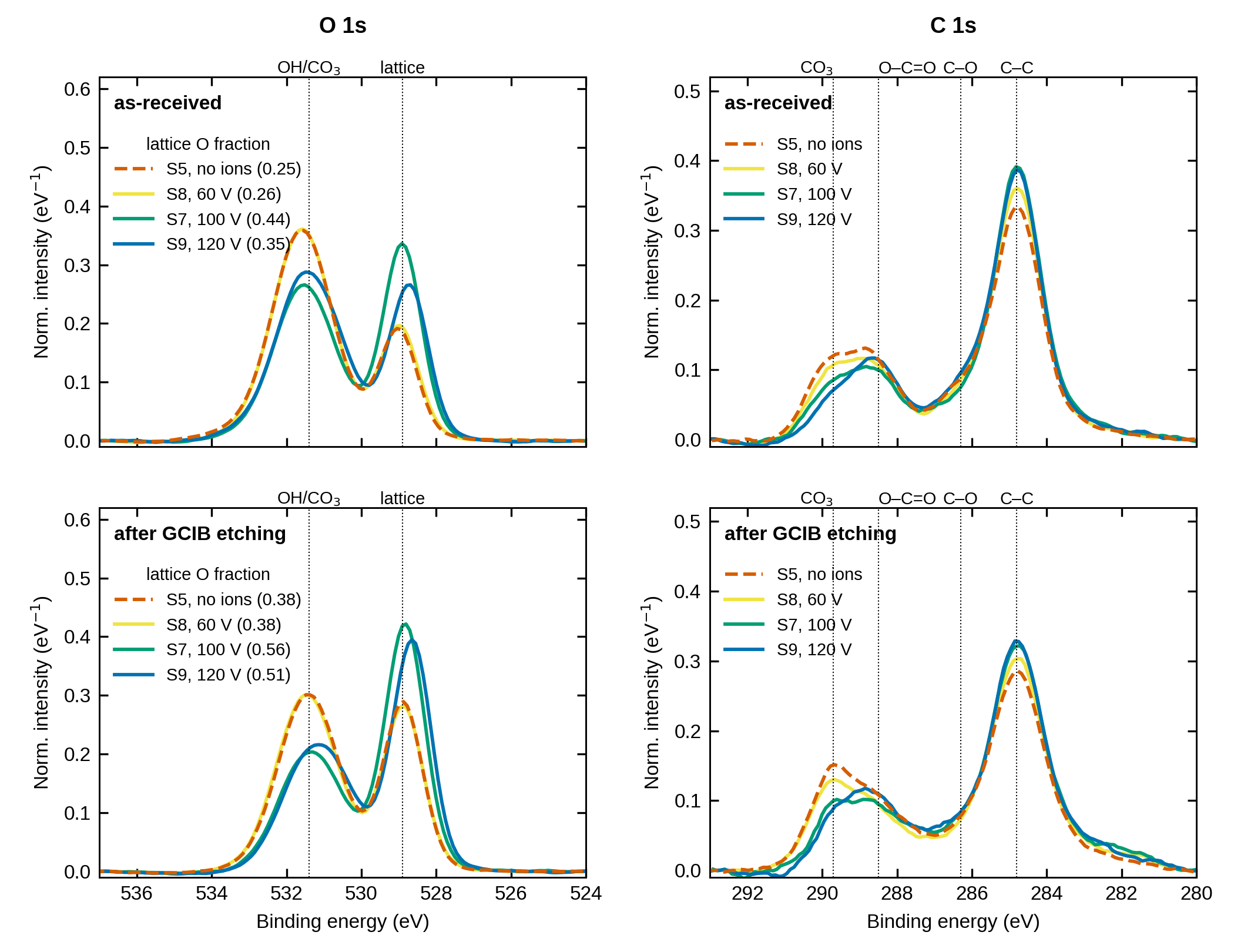}
  \end{minipage}\hfill
  \begin{minipage}[c]{0.3\textwidth}
    \centering (b)\\[2pt]
    \includegraphics[width=\linewidth]{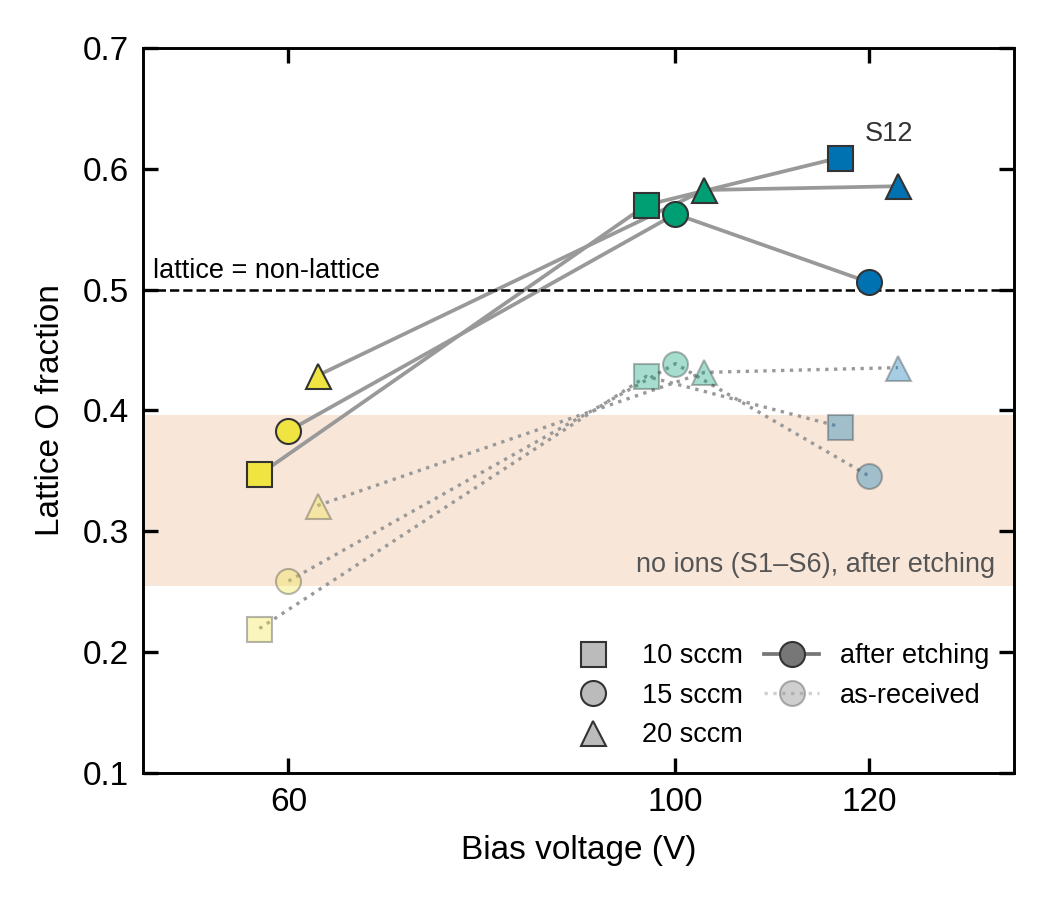}
  \end{minipage}
  \caption{(a) O\,1s and C\,1s spectra of films deposited at 15\:sccm O$_2$ without ion assistance (S5) and with PIAD at 60, 100, and 120\:V (S8, S7, S9), as-received (top) and after 6\:min GCIB etching (bottom). Spectra are background-subtracted, normalized to unit area, and smoothed over 0.5\:eV; the legend gives the lattice oxygen fraction, and dotted lines mark the component positions used in the fits. (b) Lattice oxygen fraction of all films versus bias voltage, as-received (light symbols, dotted lines) and after etching (full symbols, solid lines). Symbol shape marks the O$_2$ flow (squares 10, circles 15, triangles 20\:sccm); the shaded band spans the films deposited without ion assistance (S1--S6) after etching, and the dashed line marks equal lattice and non-lattice contributions. S12 was measured in a separate session.}
  \label{fig:xps}
\end{figure*}

Survey spectra of all films contained only Gd, O, and C. High-resolution Ar\,2p spectra additionally showed a weak Ar signal in films deposited at 100 and 120\:V, which is discussed below. The Gd\,4d maximum at 140.8--142.1\:eV and the Gd\,3d$_{5/2}$ line at $\approx 1186.5\:\rm eV$, accompanied by a satellite 9.9\:eV higher, agree with Gd$^{3+}$ in Gd$_2$O$_3$~\cite{Barreca2007}. The O\,1s spectra (Fig.~\ref{fig:xps}a) consist of a lattice Gd--O component at 528.7--529.2\:eV and a high-binding-energy component at 531.0--531.6\:eV, in agreement with the values reported for air-exposed Gd$_2$O$_3$ films (529.0 and 531.5\:eV)~\cite{Barreca2007} and the separation of $\approx 2.5\:\rm eV$ also matches the hydroxide feature observed on oxidized Gd~\cite{WandeltBrundle1985}. Besides adventitious C--C/C--H (284.8\:eV), C--O (286.3\:eV), and O--C=O (288.3--288.6\:eV), the C\,1s spectra contain a component at 289.6--289.9\:eV that identifies carbonate, the product of the well-known reaction of Gd$_2$O$_3$ with atmospheric CO$_2$ and H$_2$O~\cite{Barreca2007, WandeltBrundle1985}. An additional Gd-related satellite under the C\,1s region was excluded from quantification.
 
Each film was analyzed as-received and after 6\:min of GCIB etching. Cluster ions were used because monatomic Ar$^+$ reduces both Gd(OH)$_3$ and Gd$_2$O$_3$~\cite{WandeltBrundle1985} and preferentially removes oxygen from oxides~\cite{Simpson2017, Steinberger2015}. No Ar was detected after etching in films grown without ion assistance, so the cluster beam did not implant Ar. Etching lowered the carbon content from 29--36 to 19--28\:at.\% but did not remove the high-binding-energy O\,1s component, which still accounted for 60--75\:\% of the oxygen signal in films deposited without ions and 57--65\:\% in films deposited at 60\:V. As the probed depth after etching is only a few nanometers, these values describe the near-surface region of the films. The persistence of the non-lattice component nevertheless shows that it is not limited to an adsorbed surface layer, in line with the hydroxide distributed through the reacted layer of oxidized Gd~\cite{WandeltBrundle1985}.
 
The fraction of oxygen in the lattice component depends mainly on the bias voltage (Fig.~\ref{fig:xps}b). After etching, films deposited without ion assistance reach 0.25--0.40 and films deposited at 60\:V 0.35--0.43, i.e.\ the same range, whereas films deposited at 100 and 120\:V reach 0.51--0.61, so that lattice oxygen becomes the main oxygen species. The as-received spectra follow the same order (0.12--0.32 versus 0.35--0.44). The O$_2$ flow has no systematic effect at any bias, and the spread between flows at the same bias (up to $\approx 0.1$) indicates the reproducibility of the series. Without ion assistance, the lattice fraction increases with the deposition rate at 15\:sccm, from 0.25 at 0.25\:nm/s to 0.40 at 1.5\:nm/s. The effect of ion assistance therefore shows a threshold between 60 and 100\:V rather than a gradual increase with bias.
 
The lattice fraction closely follows the packing density of the films, represented by the refractive index obtained from ellipsometry (Section~\ref{sec:optics}) across all 15 films. Less dense films, with more internal surface along the column boundaries, take up more carbonate and hydroxyl on air exposure, whereas ion bombardment at 100\:V and above densifies the films enough to reduce this uptake substantially.
 
The carbon species show the same dependence. After etching, carbonate carbon amounts to 5.9--7.2\:at.\% in films deposited without ions or at 60\:V and 3.2--4.8\:at.\% in films deposited at 100 and 120\:V, and total carbon to 25--28 and 19--22\:at.\%, respectively. After etching, carbonate alone accounts for $\approx 39\:\%$ of all oxygen in the films deposited without ions or at 60\:V and $\approx 26\:\%$ at 100 and 120\:V, leaving at most $\approx 10\:\%$ for hydroxyl. The non-lattice O\,1s component thus reflects mainly carbonate, consistent with the carbonate- and bicarbonate-rich surface reported for Gd$_2$O$_3$ films \cite{Barreca2007} and with the carbonate layer formed on air-exposed La$_2$O$_3$ \cite{Ramana2011}. Because this balance depends on the relative sensitivity factors of C and O, it should be regarded as semi-quantitative.

The O/Gd ratio after etching is 1.98--2.24 for films deposited without ions, 1.87--2.05 at 60\:V, and 1.58--1.67 at 100 and 120\:V. All values exceed the nominal 1.5 because they include carbonate, hydroxyl, and organic oxygen, and the excess decreases in the same order as the non-lattice fraction. The $\rm Gd_2O_3$ reference powder, measured as received under identical conditions, shows the same surface carbonation (O/Gd = 2.0--2.3, 38--53\:at.\% C), so the O/Gd ratio reflects mainly the surface reaction with air and cannot be used to assess the stoichiometry of the oxide itself. The Gd\,3d and Gd\,4d spectra of all films correspond to Gd$^{3+}$ without any reduced component, so XPS shows no sign of a substoichiometric oxide, but possible smaller oxygen deficiencies are below XPS detection limit.
 
A weak Ar\,2p signal, with a peak-to-background ratio of 3--10\:\%, was detected only in films deposited at 100 and 120\:V. It was not reduced by etching and was absent in films deposited without ions or at 60\:V, indicating that Ar is incorporated during growth by the energetic ions. As this signal is close to the detection limit of XPS, the Ar content was not quantified, and the Ar\,2p signal is used only as a qualitative indicator of ion incorporation (all raw data including C\,1s, O\,1s fits are shown in the Supplementary file).
 
\subsection{Hydroxyl and carbonate in the film volume (FTIR)}\label{sec:ftir}
Even after etching, the XPS probes only a few nanometers of the films, and cannot show whether carbonate and hydroxyl are confined to the near surface or distributed through the film. FTIR samples the full film thickness and was therefore used to follow both species in the film volume through the O--H stretching band (about 3000--3700\:cm$^{-1}$) and the asymmetric stretching mode ($\nu_3$) of carbonate (about 1350--1550\:cm$^{-1}$). If the XPS trend reflects the film volume, both bands should be strongest in films deposited without ion assistance or at 60\:V and weakest in films deposited at 100 and 120\:V.

\begin{figure*}[htbp]
  \centering
  \includegraphics[width=0.8\textwidth]{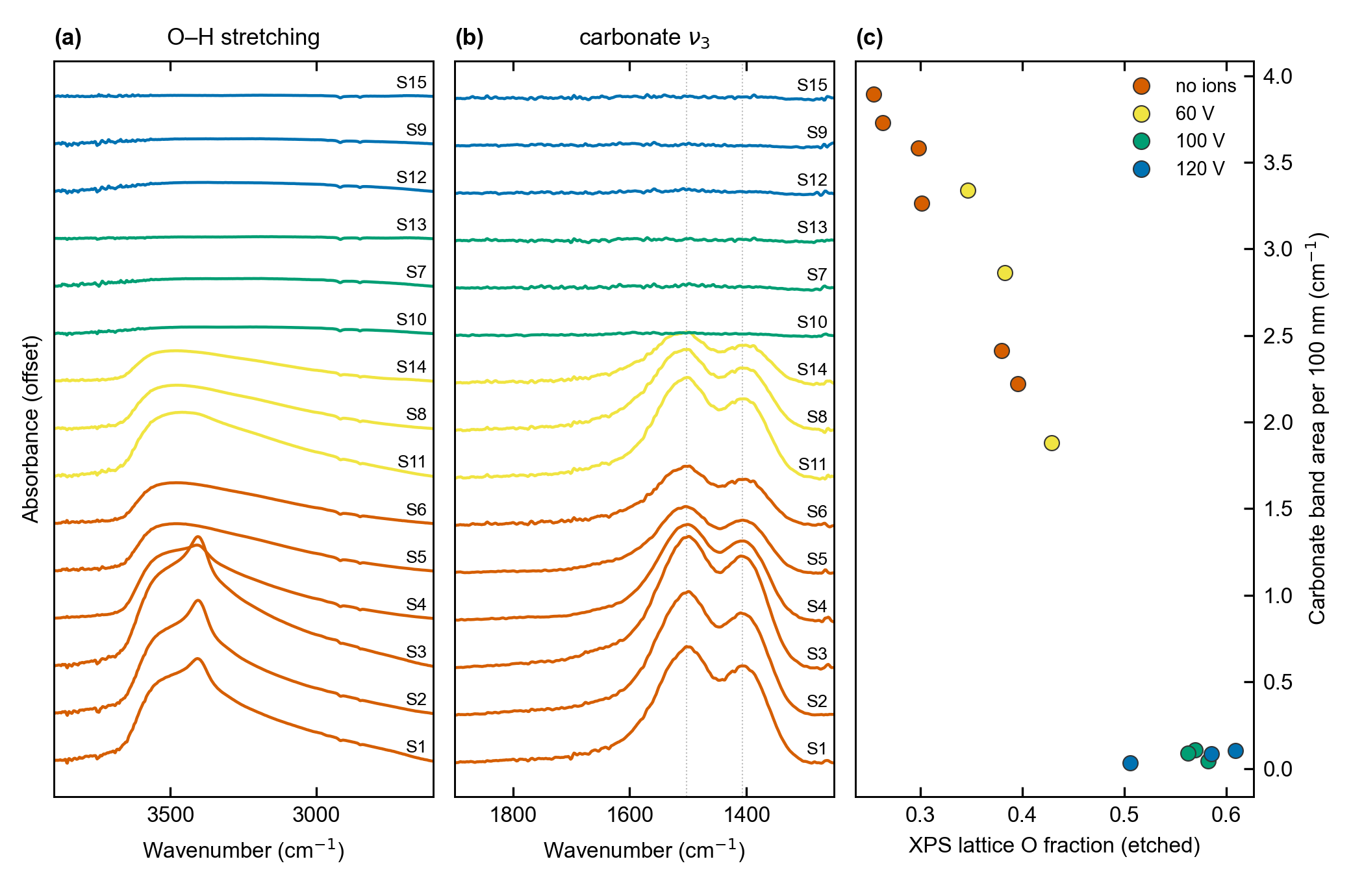}
  \caption{FTIR relative absorbance, $A_\mathrm{rel}$ (Eq.~\eqref{eq:arel}) after subtraction of a local linear baseline, of all films in the (a) O--H stretching and (b) carbonate $\nu_3$ regions, stacked by deposition condition: without ion assistance (red) and with PIAD at 60\:V (yellow), 100\:V (green), and 120\:V (blue). Dotted lines in (b) mark the carbonate doublet at 1502 and 1407\:cm$^{-1}$. (c) Carbonate band area (1300--1620\:cm$^{-1}$) per 100\:nm of film thickness versus the XPS lattice oxygen fraction after etching.}
  \label{fig:ftir}
\end{figure*}

Figure~\ref{fig:ftir} confirms this expectation. Films deposited without ion assistance or at 60\:V show a broad O--H band with a maximum at 3460--3480\:cm$^{-1}$, which in S1--S4 carries an additional sharp component at 3406--3410\:cm$^{-1}$, together with a carbonate $\nu_3$ doublet at 1502 and 1407\:cm$^{-1}$. The doublet positions agree with those of Gd(OH)CO$_3$ (1504 and 1408\:cm$^{-1}$)~\cite{Di2012}, and the O--H and carbonate band areas vary together, indicating a hydroxycarbonate. In films deposited at 100 and 120\:V neither band is detected. Among the porous films, the carbonate content decreases with deposition rate, from 3.9 at 0.25\:nm/s to 2.2\:cm$^{-1}$ per 100\:nm at 1.5\:nm/s, and, at 60\:V, with O$_2$ flow, from 3.3 at 10\:sccm to 1.9 at 20\:sccm. The carbonate band area per thickness correlates closely with the XPS lattice oxygen fraction after etching (Fig.~\ref{fig:ftir}c).

Together, XPS and FTIR locate the hydroxycarbonate. In films deposited without ions or at 60\:V it extends through the whole film, presumably along the intercolumnar voids, whereas in films deposited at 100 and 120\:V the carbonate detected by XPS after etching is confined to the near surface. The Gd(OH)CO$_3$ stoichiometry, with one hydroxyl group per carbonate, also explains why the XPS carbon--oxygen balance leaves only a small share of the oxygen for hydroxyl.

In summary, the chemical composition of the films is controlled by the ion energy rather than by the oxygen flow. Within the investigated range, the O$_2$ flow has negligible effect on the lattice oxygen fraction, while a higher deposition rate improves it moderately in films grown without ion assistance. Ion assistance at 60\:V leaves the films chemically indistinguishable from non-assisted ones, whereas bombardment at 100\:V and above makes lattice oxygen the dominant oxygen species near the surface and removes the hydroxycarbonate from the film volume. In the porous films, the hydroxycarbonate formed on air exposure fills the intercolumnar voids through the whole film thickness, so their effective composition, and with it their optical constants, can be expected to depend on the ambient atmosphere. The consequences of this difference for crystal structure, surface morphology, stress, and optical properties are examined in the following sections.

\subsection{Crystal structure (XRD)}\label{sec:xrd}
\begin{figure}
    \centering
    \includegraphics[width=1\linewidth]{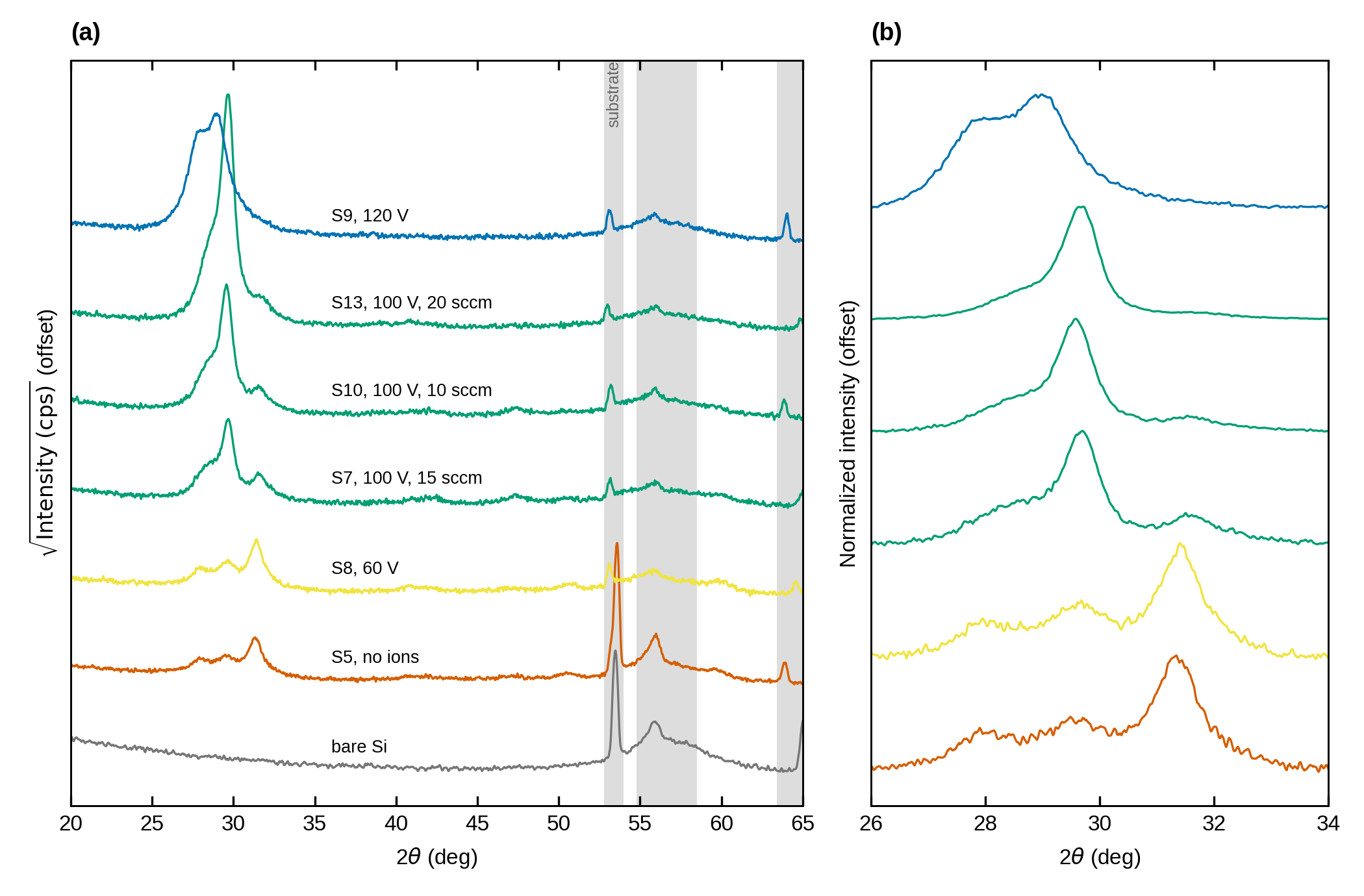}
    \caption{XRD patterns recorded at a fixed incidence angle of $7^\circ$. (a) Films deposited without ion assistance (S5) and with PIAD at 60\:V (S8), 100\:V (S7, S10, and S13 at 15, 10, and 20\:sccm O$_2$), and 120\:V (S9), together with the uncoated Si substrate; square root of the intensity in counts per second. Gray bands mark features that also appear on the bare substrate. (b) Main peak region after subtraction of a linear background (normalized to the maximum of each pattern).}
    \label{fig:xrd}
\end{figure}

All films diffract only between 26 and $33^\circ$ (Fig.~\ref{fig:xrd}). The sharp reflections at 53--$54^\circ$ and near $64^\circ$ and the broad feature at 55--$58^\circ$ also appear on the uncoated substrate and are not considered further (XRD of bare Si is shown in Supplementary file).

The patterns fall into the same groups as the chemical composition. Films deposited without ions (S5) and at 60\:V (S8) show weak diffraction peaks, the strongest at 31.3--$31.5^\circ$ with a full width at half maximum (FWHM) of 0.8--$1.5^\circ$, accompanied by weaker and broader features near 28 and $29.6^\circ$. At 100\:V, the strongest diffraction peak moves to 29.6--$29.7^\circ$ and becomes much more intense, while the peak at $31.5^\circ$ weakens. Its width is nearly the same for all three films (FWHM $\approx0.85^\circ$), but its height is about four times larger at 20\:sccm (S13) than at 10 and 15\:sccm. As these films have nearly the same thickness (118--121\:nm), the difference reflects their crystallinity or preferred orientation rather than the diffracting volume. At 120\:V (S9), the pattern changes into a broad maximum at $29.0^\circ$ with a shoulder near $27.9^\circ$, about $2^\circ$ wide, indicating smaller or more disordered crystallites.

The observed reflections do not match the cubic bixbyite structure of bulk $\rm Gd_2O_3$, whose strongest reflections, (222) and (400), lie at $2\theta \approx 28.6^\circ$ and $33.1^\circ$. The dominant reflections at 29.6--$29.7^\circ$ and 31.3--$31.5^\circ$, together with the weak feature near $28^\circ$, instead correspond to the ($\bar{4}02$), ($\bar{3}10$), and (111) reflections of the monoclinic B-type phase, as indexed for evaporated $\rm Gd_2O_3$ films by Grave et al.~\cite{Grave2012}.

The transition to well-crystallized films at 100\:V thus coincides with the densification observed by XPS, FTIR, and ellipsometry, and the broadening at 120\:V with the onset of strong compressive stress (Section~\ref{sec:stress}). The microstructure of evaporated films is generally governed by the deposition conditions, in particular the substrate temperature relative to the melting point and the energy of the arriving particles, as shown in~\cite{Movchan1969, Messier1984} for different oxides. For $\rm Gd_2O_3$, the crystallinity and microstructure vary with substrate temperature, deposition rate, and O$_2$ pressure~\cite{Sahoo2003, Grave2012}, and the compressive stress introduced by ion bombardment can change the crystal phase~\cite{Grave2014}.

\subsection{Surface morphology (AFM)}\label{sec:afm}
\begin{figure*}[htbp]
  \centering
  \begin{subfigure}[b]{0.24\textwidth}
    \centering
    \includegraphics[width=\linewidth]{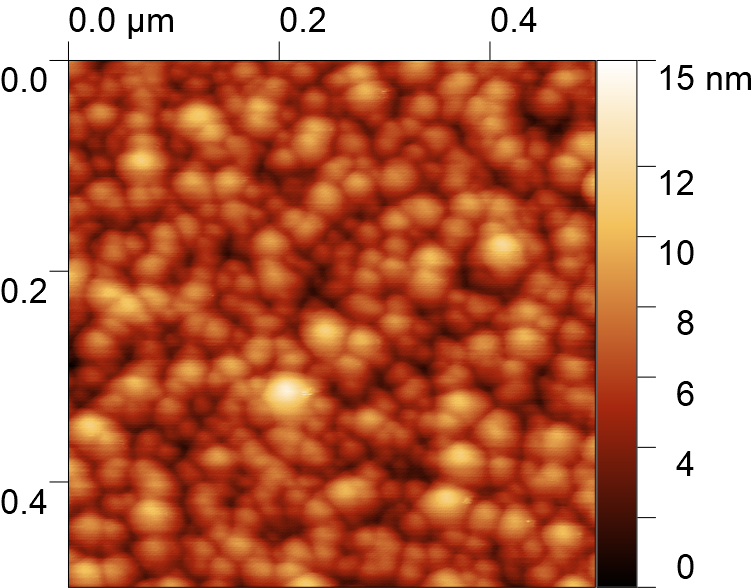}
    \caption{S5, no ions, $\sigma = 1.72\:\rm nm$}
    \label{fig:afm_S5}
  \end{subfigure}\hfill
  \begin{subfigure}[b]{0.24\textwidth}
    \centering
    \includegraphics[width=\linewidth]{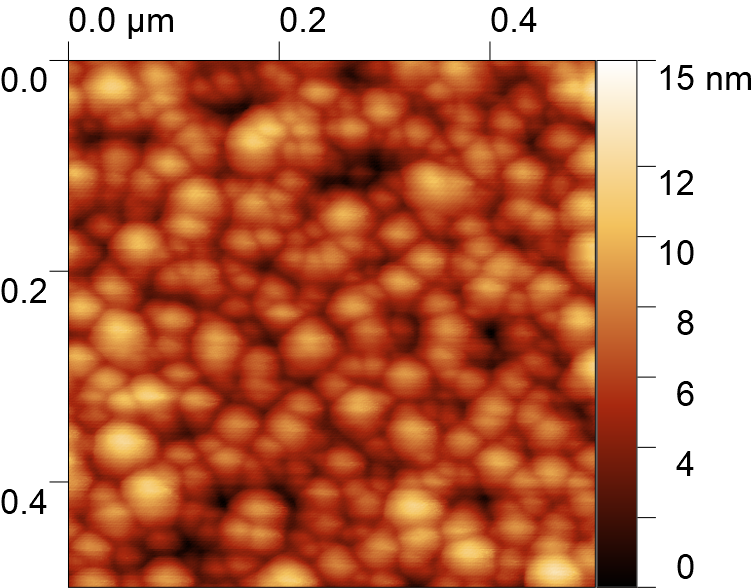}
    \caption{S8, 60\:V, $\sigma = 1.74\:\rm nm$}
    \label{fig:afm_S8}
  \end{subfigure}\hfill
  \begin{subfigure}[b]{0.24\textwidth}
    \centering
    \includegraphics[width=\linewidth]{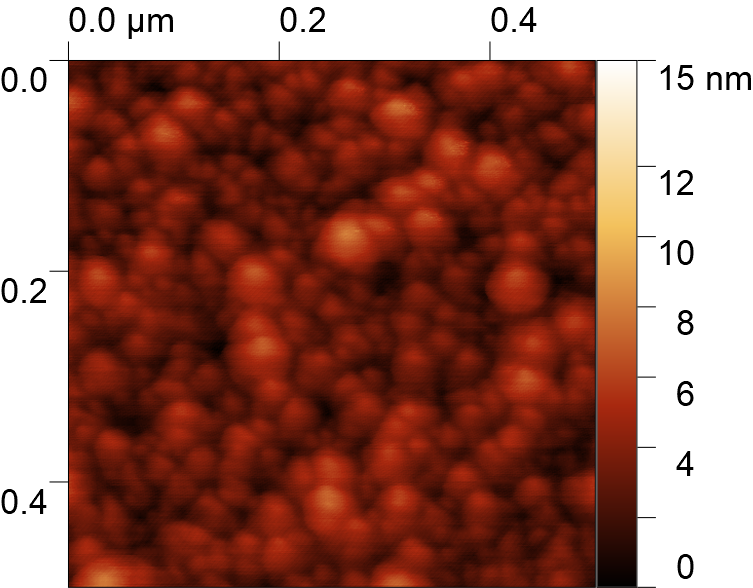}
    \caption{S7, 100\:V, $\sigma = 1.15\:\rm nm$}
    \label{fig:afm_S7}
  \end{subfigure}\hfill
  \begin{subfigure}[b]{0.24\textwidth}
    \centering
    \includegraphics[width=\linewidth]{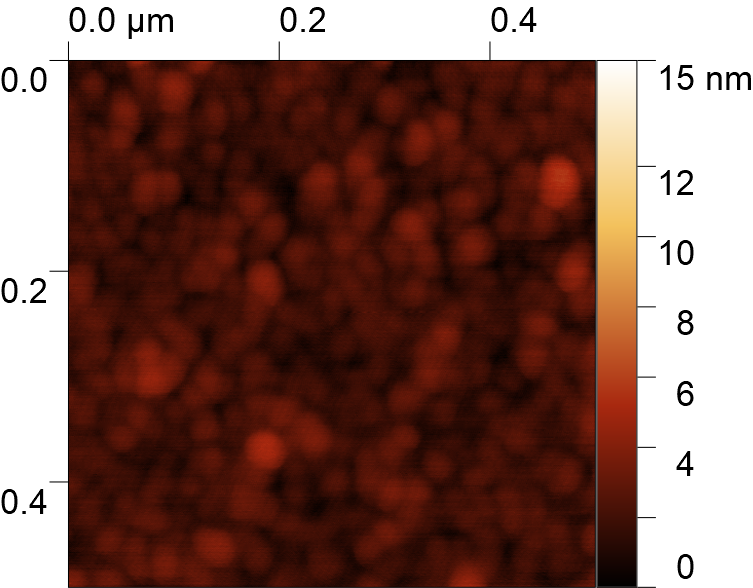}
    \caption{S9, 120\:V, $\sigma = 0.64\:\rm nm$}
    \label{fig:afm_S9}
  \end{subfigure}
    \caption{AFM topography ($500\times500\:\rm nm$) of films deposited at 15\:sccm O$_2$ without ion assistance (a) and with PIAD at 60, 100, and 120\:V (b--d). The height scale is fixed at 0--15\:nm in all images to emphasize the difference between samples.}
  \label{fig:afm}
\end{figure*}

All films have smooth, fine-grained surfaces (Fig.~\ref{fig:afm}) with an RMS roughness $\sigma$ between 0.64 and 2.20\:nm and an autocorrelation length $\tau$ between 13 and 31\:nm (Table~\ref{tab:dep_cond}). The roughness follows the same grouping as the chemical composition. Films deposited without ion assistance ($\sigma = 1.10$--$2.20\:\rm nm$) and at 60\:V (1.74--1.86\:nm) are clearly rougher than films deposited at 100 and 120\:V (0.64--1.15\:nm), with S12 (1.52\:nm) as the only exception. Without ion assistance, $\sigma$ increases with the oxygen flow at 0.25\:nm/s, from 1.10\:nm at 5\:sccm to 2.20\:nm at 15\:sccm, and decreases with the deposition rate at 15\:sccm, to 1.46\:nm at 1.5\:nm/s. The autocorrelation length, a measure of the lateral size of the surface features, is largest for the slowly grown films without ions (23--31\:nm at 0.25\:nm/s) and lies between 13 and 22\:nm for all other films, without a systematic dependence on the bias voltage.

The thickness of the EMA surface layer obtained from ellipsometry follows the same trend as $\sigma$, ranging from 4.6 to 9.8\:nm in films deposited without ions or at 60\:V and from 1.1 to 2.9\:nm in films deposited at 100 and 120\:V. Roughness values obtained by AFM and by optical methods are generally not identical, because the two techniques are sensitive to different spatial frequencies of the surface and the optical value also includes any less dense surface region~\cite{Franta2002}. For amorphous silicon films, Fujiwara et al.\ found $d_\mathrm{EMA} = 1.5\,\sigma + 0.4\:\rm nm$ and attributed the intercept to a less densely packed surface layer that ellipsometry interprets as roughness but AFM does not resolve~\cite{Fujiwara2000}. The films deposited at 100 and 120\:V follow this relation within 1.0\:nm, whereas in the films deposited without ions or at 60\:V $d_\mathrm{EMA}$ exceeds it by several nanometers (see Table~\ref{tab:dep_cond}). In these porous films with columnar structure~\cite{Macleod1986}, the EMA layer therefore describes not only the surface topography but also a less dense near-surface region, consistent with the hydroxycarbonate detected by XPS and FTIR.

\subsection{Film stress}\label{sec:stress}

All films except S7 and S10 are compressive, with stresses of up to $-680\:\rm MPa$, and the sign and magnitude follow the same two regimes as the chemical composition. Films deposited without ion assistance are compressive, $-255$ to $-434\:\rm MPa$, and those deposited at 60\:V less so, $-159$ to $-166\:\rm MPa$, independent of the O$_2$ flow. Evaporated oxide films without ion assistance usually grow under tensile intrinsic stress~\cite{Ennos1966}, so the compressive values point to an expansion of the porous films after deposition. Adsorption of water in the pores of evaporated films is known to shift their stress toward compression~\cite{Hirsch1980}, and the hydroxycarbonate that forms throughout the volume of these films on air exposure (Section~\ref{sec:ftir}) adds to this expansion, as it fills the intercolumnar voids with a phase of lower density than the oxide.

At 100 and 120\:V, the films are dense and free of carbonate (Section~\ref{sec:ftir}), and the sign of their stress follows the discharge voltage $U_\mathrm{D}$ rather than the bias voltage. The APS was operated at a set $U_\mathrm{B}$ and a constant discharge current of 50\:A, while $U_\mathrm{D}$ and the coil current were established by the feedback control of the source. $U_\mathrm{D}$ thus reflects the state of the plasma, and at the same $U_\mathrm{B}$ it differs by up to 20\:V between the films (see Table~\ref{tab:dep_cond}). At the constant discharge current, $U_\mathrm{D}$ is proportional to the discharge power, which ranges from 5.0 to 6.5\:kW for the films deposited at 100 and 120\:V. A higher discharge power increases the plasma density and thus the ion flux to the substrate, while the ion energy is set mainly by $U_\mathrm{B}$. The films with $U_\mathrm{D} \le 114$~V are tensile, with $+73$~MPa for S10 and $+141$~MPa for S7, while all films with $U_\mathrm{D} \ge 115$~V are compressive, with $-206$~MPa for S13 at 100~V bias and $-85$, $-680$, and $-444$~MPa for S12, S9, and S15 at 120~V. In the atomic peening model, the incoming ions and the atoms they recoil are implanted below the growing surface, where they expand the film and generate compressive stress~\cite{Windischmann1992}. This stress grows with the ion flux and with the square root of the ion energy until thermal spikes relax it~\cite{Davis1993}, so a higher discharge power makes even a film deposited at 100\:V compressive, as for S13. The magnitude of the stress, however, does not scale with $U_\mathrm{D}$ alone. S15, deposited at the highest $U_\mathrm{D}$ of 130~V, is less compressive than S9 at 125~V, so the oxygen flow also affects the stress of the densest films. The two most compressive films, S9 and S15, are also the smoothest, with an RMS roughness of 0.64 and 0.65\:nm, which is consistent with the strongest densification by ion bombardment.

As $\rm Gd_2O_3$ expands more than Si on heating~\cite{Stecura1961, Okada1984}, cooling from the deposition temperature contributes a tensile thermal stress. A small tensile stress is favorable for multilayer coatings, because SiO$_2$, the usual low-index partner of UV high-index materials, is compressive when deposited by evaporation and in particular by PIAD~\cite{Thielsch2002, Stenzel2009}. In $\rm Gd_2O_3$/SiO$_2$ stacks, tensile $\rm Gd_2O_3$ layers therefore reduce the net stress instead of adding to it.

Therefore, the stress defines the upper limit of the useful ion energy, while the chemistry defines the lower one. Below 100\:V, the films remain porous, take up hydroxycarbonate, and become compressive by expansion. Above $U_\mathrm{D}\approx115$\:V, the ion flux becomes high enough for atomic peening to make them compressive during growth. At 10\:sccm, the stress remains within $\pm85\:\rm MPa$ at both 100 and 120\:V, which makes this flow the most robust choice for stress-balanced multilayers with SiO$_2$, while the films deposited at 100\:V and 10--15\:sccm combine a dense, carbonate-free volume with a low tensile stress.

\subsection{Optical properties}\label{sec:optics}
\begin{figure*}[htbp]
  \centering
  \includegraphics[width=\textwidth]{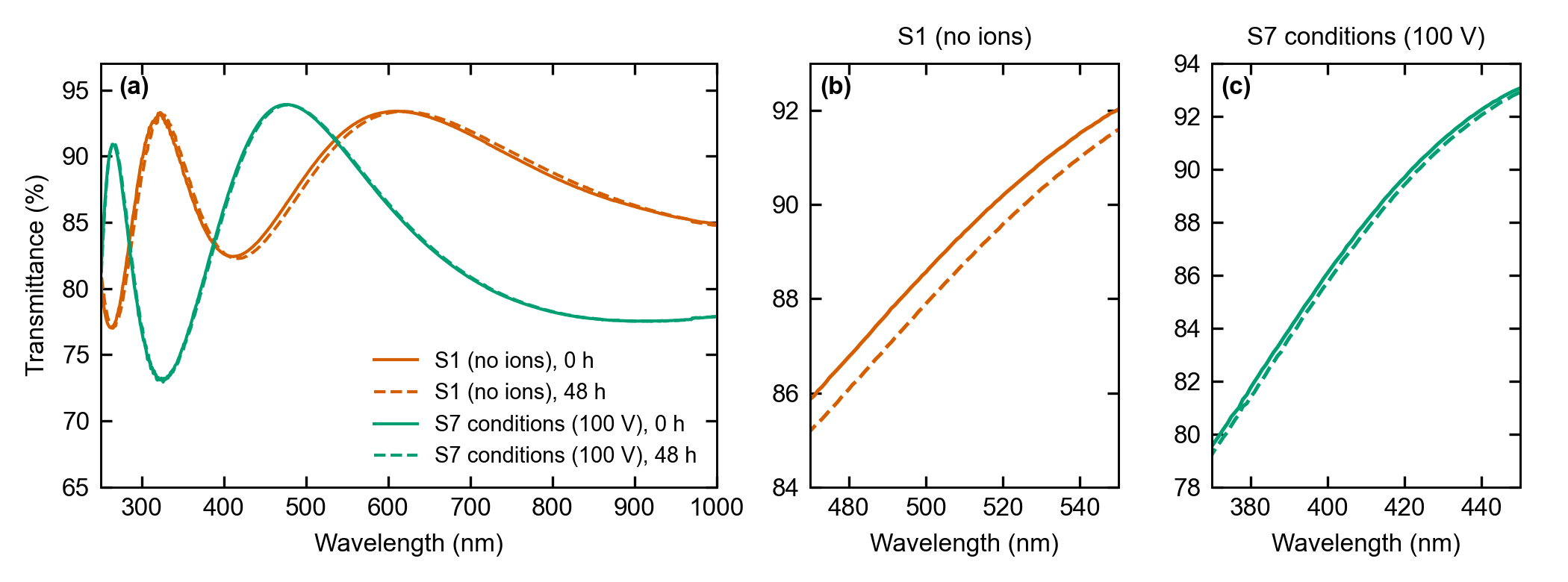}
  \caption{Transmittance of films on JGS1 measured immediately after venting (solid) and after 48\:h in ambient air (dashed): S1, deposited without ion assistance (red), and a film deposited under the conditions of S7 at 100\:V (green). (a) Full spectra; shaded regions mark the ranges shown in (b) and (c). (b, c) Detail of a fringe flank.}
  \label{fig:venting}
\end{figure*}

The porous films changed their optical thickness after venting (Fig.~\ref{fig:venting}). Within 48\:h of exposure to ambient air, the interference fringes of S1, deposited without ion assistance, shifted toward longer wavelengths, corresponding to an increase in optical thickness of $\approx1.1\:\%$. A film deposited under the conditions of S7 (100\:V) changed by only $\approx0.3\:\%$. The larger shift of the porous film is consistent with the uptake of water into the open pores of the columnar films and with the formation of hydroxycarbonate throughout their volume (Section~\ref{sec:ftir}). The small change of the dense film agrees with the carbonate confined to its near surface, measured by XPS (Section~\ref{sec:xps}). Recognizable changes occurred within the first 48\:h after venting, and later measurements remained the same within the measurement error. Since the ellipsometric measurements were performed at $\approx7$~days after deposition, the optical constants reported below describe the films in their stabilized state in air.

The Kramers--Kronig consistent B-spline fits showed that the dielectric function of all films is dominated by a single absorption onset above $\approx5\:\rm eV$, and the Cody--Lorentz model reproduced the measured data with an MSE of 10--23 (Table~\ref{tab:optics}). Weak absorption below the gap, with $k \lesssim 10^{-2}$, cannot be determined unambiguously from these data, because its effect on $\Psi$ and $\Delta$ can be compensated by small changes of the absorption edge in the oscillator model. This well-known correlation is typical for ellipsometric analysis of weakly absorbing films and is removed by adding intensity-based measurements such as transmittance~\cite{Hilfiker2008, Fujiwara2007}. The ellipsometric $k$ below $E_\mathrm{g}$ is therefore not used, and sub-gap absorption is evaluated from spectrophotometry in Section~\ref{sec:subgap}.

\begin{figure*}[htbp]
  \centering
  \includegraphics[width=0.75\textwidth]{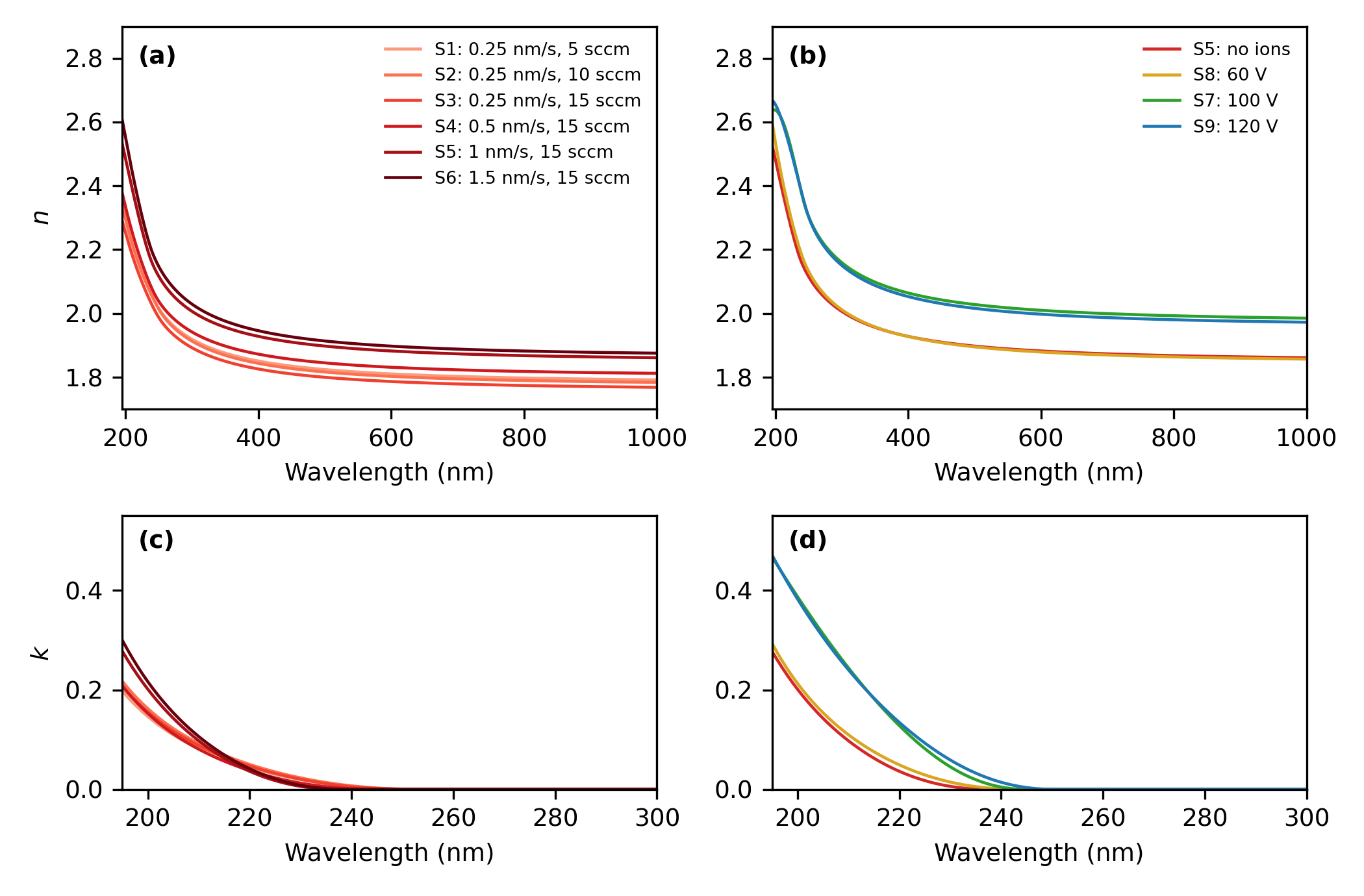}                                                  \caption{Optical constants from spectroscopic ellipsometry: refractive index $n$ (a, b) and extinction coefficient $k$ near the absorption edge (c, d). (a, c) Films deposited without ion assistance at different deposition rates and oxygen flows (S1--S6). (b, d) Films deposited at 1\:nm/s and 15\:sccm O$_2$ without ions (S5) and with PIAD at 60, 100, and 120\:V (S8, S7, S9).}
  \label{fig:nk}
\end{figure*}

Without ion assistance (Fig.~\ref{fig:nk}a, c), the refractive index depends mainly on the deposition rate. At 15\:sccm O$_2$, $n$ at 550\:nm increases from 1.79 at 0.25\:nm/s (S3) to 1.84, 1.89, and 1.90 at 0.5, 1, and 1.5\:nm/s (S4--S6), and at 257\:nm from 1.97 to 2.12. At the lowest rate, the oxygen flow has a smaller effect. The absorption edge follows the deposition rate in the same way. At 0.25\:nm/s, $E_\mathrm{g} = 4.88$--$4.92\:\rm eV$ and $E_{04} = 5.34$--$5.38\:\rm eV$, independently of the oxygen flow, whereas at 0.5--1.5\:nm/s both shift to higher energies, to $E_\mathrm{g} = 5.05$--$5.21\:\rm eV$ and $E_{04} = 5.46$--$5.51\:\rm eV$. The films deposited at higher rates also contain less hydroxycarbonate (Section~\ref{sec:ftir}) and more lattice oxygen near the surface (Section~\ref{sec:xps}), suggesting that their denser packing leaves fewer disordered, hydrated regions that broaden the absorption edge.

Ion assistance changes the optical constants only from 100\:V onward (Fig.~\ref{fig:nk}b, d). At 60\:V, $n$ and the absorption edge are nearly the same as the non-assisted films, with $n = 1.89$ at 550\:nm and 2.11 at 257\:nm. Within the 60\:V films, $n$ at 550\:nm increases with the oxygen flow from 1.85 (S11) to 1.89 and 1.92 (S8, S14), following the decreasing hydroxycarbonate content (Section~\ref{sec:ftir}). At 100 and 120\:V, $n$ rises to 1.99--2.04 at 550\:nm and to 2.27--2.31 at 257\:nm. At the same time, the absorption edge shifts to lower energies, with $E_{04} = 5.16$--$5.27\:\rm eV$ compared with 5.32--5.51\:eV in the porous films. At 100\:V, $E_{04}$ is independent of the oxygen flow (5.24--5.27\:eV), whereas at 120\:V $E_{04}$ increases with the oxygen flow from 5.16\:eV at 10\:sccm (S12) to 5.20 and 5.26\:eV at 15 and 20\:sccm (S9, S15). The shift of the edge thus accompanies the densification and crystallization of the films (Section~\ref{sec:xrd}) and is largest at the highest ion energy combined with the lowest oxygen supply, which points to defects created by the ion bombardment.

\begin{table}[htbp]
  \centering
  \caption{Optical properties. Refractive index $n$ at 550 and 257\:nm, Cody--Lorentz gap $E_\mathrm{g}$, and energy $E_{04}$ at which the absorption coefficient reaches $10^4\:\rm cm^{-1}$, all from spectroscopic ellipsometry, and optical losses $L_{257}$ at 257\:nm from spectrophotometry on JGS1.}
  \label{tab:optics}
  \begin{tabular}{lccccc}
    \hline
    Sample & $n_{550}$ & $n_{257}$ & $E_\mathrm{g}$ & $E_{04}$ & $L_{257}$ \\
           &           &           & [eV]           & [eV]     & [\%] \\
    \hline
    S1  & 1.82 & 1.99 & 4.90 & 5.38 & 0.6 \\
    S2  & 1.81 & 1.99 & 4.88 & 5.34 & 0.4 \\
    S3  & 1.79 & 1.97 & 4.92 & 5.37 & 0.8 \\
    S4  & 1.84 & 2.02 & 5.05 & 5.46 & 0.3 \\
    S5  & 1.89 & 2.09 & 5.21 & 5.51 & 0.6 \\
    S6  & 1.90 & 2.12 & 5.19 & 5.49 & 0.6 \\
    S7  & 2.02 & 2.27 & 5.06 & 5.27 & 3.7 \\
    S8  & 1.89 & 2.11 & 5.09 & 5.42 & 0.7 \\
    S9  & 2.01 & 2.27 & 4.95 & 5.20 & 8.0 \\
    S10 & 2.02 & 2.29 & 5.01 & 5.24 & 5.3 \\
    S11 & 1.85 & 2.03 & 5.11 & 5.45 & 0.4 \\
    S12 & 1.99 & 2.27 & 4.86 & 5.16 & 5.6 \\
    S13 & 2.03 & 2.30 & 5.02 & 5.25 & 5.1 \\
    S14 & 1.92 & 2.17 & 4.97 & 5.32 & 1.6  \\
    S15 & 2.04 & 2.31 & 5.03 & 5.26 & 5.1 \\
    \hline
  \end{tabular}
\end{table}

\subsection{Sub-gap absorption}\label{sec:subgap}
\begin{figure*}[htbp]
  \centering
  \includegraphics[width=0.75\textwidth]{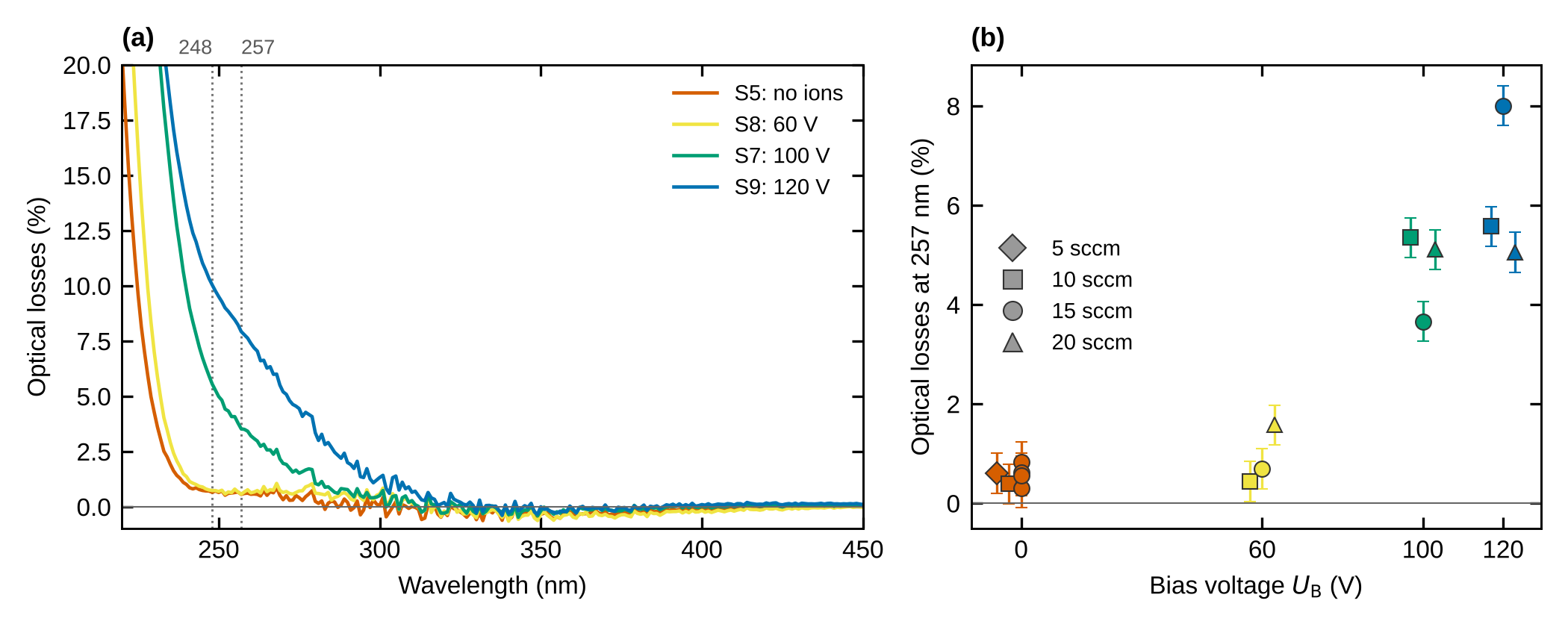}
  \caption{Optical losses $L = 1 - R - T$ of films on JGS1, corrected for the bare substrate. (a) Spectra of films deposited at 1\:nm/s and 15\:sccm O$_2$ without ions (S5) and with PIAD at 60, 100, and 120\:V (S8, S7, S9), where dotted lines mark 248 and 257\:nm. (b) Optical losses at 257\:nm of all films versus bias voltage.}
  \label{fig:absorptance}
\end{figure*}

The optical losses $L = 1 - R - T$ of the films on JGS1, corrected for the bare substrate, reveal absorption below the gap that ellipsometry cannot resolve (Fig.~\ref{fig:absorptance}). In films deposited without ion assistance or at 60\:V, the optical losses rise only below $\approx245\:\rm nm$ and remain within 0.3--0.8\:\% at 257\:nm, with S14 (60\:V, 20\:sccm) at 1.6\:\% as the only exception. Films deposited at 100 and 120\:V show an absorption tail that extends to $\approx300\:\rm nm$, and their optical losses at 257\:nm reach 3.7--5.3\:\% and 5.1--8.0\:\%, respectively (Table~\ref{tab:optics}). The highest value belongs to S9, which also shows the strongest compressive stress and the broadest XRD reflections (Sections~\ref{sec:xrd} and \ref{sec:stress}), and among the dense films, the lowest to S7, deposited at 100\:V and 15\:sccm. Scattering contributes only a small part of these losses in the dense films. The upper estimate $(4\pi\sigma/\lambda)^2$ with the AFM roughness gives at most 0.6\,\% at 257~nm for the films deposited at 100 and 120~V, an order of magnitude below their measured losses, and these films are also the smoothest of the series. In the rougher porous films, scattering can account for a substantial part of their small losses, so the difference between the two groups reflects absorption introduced by the ion bombardment. The densification by energetic ions is therefore accompanied by sub-gap absorption, consistent with the shift of the absorption edge to lower energies (Section~\ref{sec:optics}) and with defects present at concentrations below the detection limit of XPS (Section~\ref{sec:xps}). For applications at 257\:nm, the process window that yields dense, carbonate-free in the volume, and low-stress films therefore comes at the cost of a few percent of absorption in films of this thickness.

\section{Conclusion}\label{Conclusion}
We have mapped how oxygen flow, deposition rate, and ion energy shape $\rm Gd_2O_3$ films grown by electron-beam evaporation, linking chemical composition, structure, stress, and optical properties within one sample series. Of these variables, the ion energy proved to be decisive. The oxygen flow has little effect within 5--20\:sccm, and without ions, a higher deposition rate increases the film density only moderately.

Without ion assistance or at 60\:V, the films grow porous and columnar, take up water on venting, and accumulate gadolinium hydroxycarbonate in the intercolumnar voids throughout their volume. This keeps their refractive index at 1.79--1.92 at 550\:nm and leaves them under compressive stress. At 100\:V, the films undergo a sharp transition. They densify and crystallize in the monoclinic phase, their refractive index rises to about 2.0 at 550\:nm and 2.3 at 257\:nm, the hydroxycarbonate disappears from the film volume, and the optical thickness changes by only 0.3\,\% after venting. At 10--15\:sccm O$_2$, these films are also under low tensile stress of $+73$ and $+141$\:MPa, which makes $\rm Gd_2O_3$ a promising high-index partner for compressive SiO$_2$ in stress-balanced multilayers. Higher ion energy and discharge power push the films back into compression of up to $-680$\:MPa and shift the absorption edge further, which defines the upper limit of the process window.

The densification comes at a cost in the deep UV. In films of about 120\:nm, the optical losses at 257\:nm reach 3.7--5.3\,\% at 100\:V and up to 8\,\% at 120\:V, compared with below 1\,\% in the non-assisted films. These losses arise from the absorption edge, which shifts to lower energies and broadens in the dense films, and point to defects introduced by the ion bombardment rather than to a change in stoichiometry detectable by XPS. Toward longer wavelengths, the absorption decays rapidly, and in the films deposited at 100\:V and 10--15\:sccm the losses fall to about 0.5\,\% at 300\:nm and below this value at the XeCl wavelength of 308\:nm. These films are therefore suitable for coatings in the near UV down to about 300\:nm, whereas at 248 and 257\:nm neither the porous nor the dense films are yet satisfactory.

Future work will address the origin of the sub-gap losses and ways to reduce them, such as post-deposition annealing, a lower ion energy during the initial stage of growth, or an ion source operated with oxygen only. A depth-resolved description of the films based on the universal dispersion model~\cite{Franta17a}, combining ellipsometry, spectrophotometry, and infrared spectroscopy over a wide spectral range, together with laser damage tests, will follow.

\section*{Acknowledgement}
Authors acknowledge the project 23FUN03 HIOC, which has received funding from the European Partnership on Metrology, co-financed from the European Union’s Horizon Europe Research and Innovation Programme and by the Participating States.\\
The work was also supported by the Ministry of Education, Youth and Sport of the Czech Republic under the project CZ.02.01.01/00/22\_008/0004649.\\
The Institute of Scientific Instruments of the CAS (RVO: 68081731) and the CzechNanoLab Research Infrastructure (ID 90251), funded by MEYS CR, are gratefully acknowledged for the financial support of the measurements and sample fabrication.

\section*{CRediT authorship}
\textbf{Roman Pribyl}: Writing -- Original Draft, Writing -- Review \& Editing, Methodology, Investigation, Validation, Formal Analysis, Data Curation, Visualization; \textbf{Jindrich Oulehla}: Writing -- Original Draft, Writing -- Review \& Editing, Investigation; \textbf{Andy Riha}: Writing -- Original Draft, Investigation, Visualization, Writing -- Review \& Editing; \textbf{Miroslava Hola}: Formal Analysis, Methodology, Writing -- Review \& Editing; \textbf{Bretislav Mikel}: Funding Acquisition, Resources, Supervision, Writing -- Review \& Editing.

\section*{Declaration of Competing Interest}
The authors hereby declare that they have no financial interest and personal relationship that could influence the results in this paper.

\section*{Declaration of Generative AI Use}
Claude (Anthropic) was used to review and to improve the language of the manuscript. All fits, calculations, figures, and text were prepared and verified by the authors, who take full responsibility for the content of the article.

\section*{Data availability}
The XPS spectra and fits, AFM scans, the ellipsometric fit parameters, the X-ray diffraction pattern of the substrate and the measured curvatures of the silicon strips are given in the Supplementary Information. The raw data underlying this study will be deposited in a public repository upon publication and are available from the corresponding author upon reasonable request.

\cleardoublepage
\bibliographystyle{elsarticle-num-etal}
\bibliography{sample.bib}

\end{document}